\documentclass[nofootinbib,showpacs,preprintnumbers,amsmath,amssymb,floatfix]
{revtex4-2}
\usepackage{graphicx}

\begin{document}


\title{ROLE of DOUBLE-LOGARITHMIC APPROXIMATION in HIGH-ENERGY SPIN PHYSICS}

\vspace*{0.3 cm}

\author{B.I.~Ermolaev}
\affiliation{Ioffe Institute, 194021
 St.Petersburg, Russia}

\begin{abstract}
Double-Logarithmic Approximation (DLA) was discovered by V.V.~Sudakov, i.e. exactly 70 years ago, in the context of QED. Since that, 
DLA  
has been successfully applied to various high-energy problems in QED, QCD and EW interaction. 
First, I remind the history of DLA and then discuss application of DLA to the small-$x$ behavior 
of the DIS structure function $g_1$, demonstrating that, in contrast to DGLAP, small-$x$ asymptotics of $g_1$ in DLA acquires automatically the Regge form whereas  
the initial parton densities can be simplified down to constants.
After that I  consider Proton Spin Problem and demonstrate that the RHIC results for the parton helicities, being complemented by calculations in DLA,  provide perfect agreement with theoretical value $S_P = 1/2$. Finally, I show that involvement of  Orbital Angular 
Momentum of the partons to solve the Proton Spin Problem is incompatible with using Collinear Factorization conventionally used 
in the literature.
\end{abstract}


\maketitle

\section{Introduction}

Discovery of double logarithms (DL) was made by V.V.~Sudakov in 1956, when he studied scattering of electron off 
an off-shell photon with large virtuality. The electromagnetic vertex $\Gamma_{\mu}$ of electron is parameterized by two 
form factors: 

\begin{equation}\label{gammadef}
\Gamma_{\mu} (q) = \bar{u}(p_2)\left[\gamma_{\mu} \;f (q^2) - \frac{\sigma_{\mu \nu}q_{\nu}}{2 m}\;g(q^2)\right]u(p_1), 
\end{equation}
where we have used standard notations: $q$ stands for the photon momentum whereas $p_1$ and $p_2$ denote momenta of the electron before and 
after scattering respectively, $m$ is the electron mass, 
$\sigma_{\mu \nu} = (\gamma_{\mu}\gamma_{\nu} - \gamma_{\nu}\gamma_{\mu})/2$; 
$f(q^2)$ and $g(q^2)$ are the electron form factors. In the Born approximation, $f(q^2) = 1$ and $g(q^2) = 0$. The first-loop 
radiative corrections, $\Gamma^{(1)}_{\mu} (q)$,  to $\Gamma_{\mu} (q) $ are: 

\begin{equation}\label{gamma1}
\Gamma_{\mu}^{(1)} =  -\imath \frac{\alpha_{EM}}{4 \pi^3} \int d^4 k \frac{\bar{u}(p_2)\gamma_{\lambda} 
\left(\hat{p}_2 - \hat{k} +m\right)\gamma_{\mu} \left(\hat{p}_1 - \hat{k} +m\right) \gamma_{\lambda}u(p_1)}
{[(p_1 - k)^2 - m^2+ \imath \epsilon][(p_2 - k)^2 - m^2+ \imath \epsilon] [k^2 + \imath \epsilon]}, 
\end{equation}
where $k$ is the virtual photon momentum and $\alpha_{EM}$ is the EM coupling. Consider the form factor $f^{(1)}$, 
i.e. the contribution $\sim \gamma_{\mu}$ in $\Gamma^{(1)}_{\mu}$. Let us consider it in the deeply virtual kinematics, 
where the both photon and electron are off-shell and their virtualities obey the following relation: 

\begin{equation}\label{dvk}
s \equiv |q^2| \gg |p^2_{1,2}| \gg m^2. 
\end{equation}

The main contribution in Eq.~(\ref{gamma1}) comes from the region, where $k^3$ is small, so it is convenient to use the Sudakov parametrization 
for $k$: 

\begin{equation}\label{sudpar}
k = \alpha\;p^{\prime}_2 + \beta\;p^{\prime}_1 + k_{\perp},
\end{equation}
where the light-cone momenta $p^{\prime}_{1,2}$ are made of $p_{1,2}$: 

\begin{equation}\label{p12prime}
p^{\prime}_1 = p_1 - \left(p^2_1/s\right) p_2,~~p^{\prime}_2 = p_2 - \left(p^2_2/s\right) p_1
\end{equation}
and $k_{\perp}$ stands for the transverse component. Using the Sudakov variables, neglecting $k$ in the numerator in Eq.~(\ref{gamma1}) and dropping $m$ simplifies the integrand in Eq.~(\ref{gamma1}). 
Integration over $k_{\perp}$ is done with using the Sokhotski identity. 
%
Then each of the remaining integrations yields one logarithm, so  the first-loop contribution $f^{(1)} (s)$ to $f (s)$ is 

\begin{equation}\label{f1ab}
f^{(1)} (s) =   -\frac{\alpha_{EM}}{2 \pi} \int_{p^2_1/s}^1 \frac{d \alpha}{\alpha } 
\int_{p^2_2/s}^1 \frac{d \beta}{ \beta}
=  - \frac{\alpha_{EM}}{2 \pi} \ln \left(s/p^2_1\right) \ln \left(s/p^2_2\right). 
\end{equation}

Such contributions were named double-logarithmic (DL). 
Ref.~\cite{sud} demonstrated that integrations over momenta $k_i$ of virtual photons yield DL contributions 
to $f^{(n)} (s)$, with $n = 1,2,...$  
,  only when such photons are soft and their virtualities are small: $k_i^2 \approx 0$. This fact made it possible to 
drastically simplify involved higher-loop expressions and thereby to simplify integrating over $k_i$, which eventually  
led to 
discovery of the famous Sudakov exponentiation first for the off-shell form factor

\begin{equation}\label{sudexp}
f(s)= \exp \left[f^{(1)} (s)\right] =  \exp \left[- \frac{\alpha_{EM}}{2 \pi} \ln \left(s/p^2_1\right) \ln \left(s/p^2_2\right)\right],
\end{equation}
and then for the on-shell form factor $f_{on}$:

\begin{equation}\label{sudexpon}
f_{on}(s)= \exp \left[f^{(1)}_{on} (s)\right] =  \exp \left\{- \frac{\alpha_{EM}}{4 \pi} \left[ \ln^2 \left(s/\mu^2\right) - \ln^2 \left(m^2/\mu^2\right)\right]
\right\},
\end{equation}
 with $\mu$ being an infrared cut-off (with $\mu \ll m$). Eqs.~(\ref{sudexp},\ref{sudexpon}) present the first calculations performed with DL accuracy. The approximation, where DL contributions to any object $M$ (scattering amplitudes, form factors, etc.) 
 were calculated and collected to all orders in the coupling, 
 was named
 the double-logarithmic 
 approximation (DLA).  Although soft photons are the only source of DLs for the form factors, straightforward copying this concept to calculate $2 \to 2$ amplitudes led to incorrect results, see e.g. Refs.~\cite{abr,mil}. This was noticed and corrected in Refs.~\cite{ggfl}, where annihilation $e^+ e^- \to \mu^+ \mu^-$ was considered in the forward and 
 backward kinematics. They discovered  another, non-Sudakov  source of DLs. Namely, 
 DL contributions come from the kinematic regions, where virtual fermions (leptons and quarks) are soft. Such contributions 
 to  $2 \to 2$ amplitudes come from 
 ladder graphs\footnote {
 We keep the Feynman gauge for virtual photons and gluons throughout the paper. } and they  are absent in the case of form factors. \\
 
The annihilation amplitudes were calculated in Ref.~\cite{ggfl} by constructing 
integral equations. However, this approach was too complicated to be extended to processes involving more external particles, 
not mentioning QCD processes. A new method 
was suggested in Ref.~\cite{kl}, where the forward and backward quark-antiquark annihilation into a 
quark-antiquark pair of other flavor was considered. 
The technique of Ref.~\cite{kl} was much simpler than the one in Ref.~\cite{ggfl}, so  
it was generalized in Ref.~\cite{el} on the case of essentially inelalastic processes: emission of arbitrary number 
of gluons in $q \bar{q}$- annihilation, where amplitudes depended on many variables, as well as on $e^+e^-$- annihilation into quarks and gluons in Ref.~\cite{efl}. The key concept of Ref.~\cite{kl} was factorization of DLs coming from 
partons (quarks and gluons) with 
minimal transverse momenta, which primarily was proved in Ref.~\cite{g} in the QED context. Such contributions are infrared-divergent,  
so the IR cut-off $\mu$ has to be introduced. Its value is arbitrary and therefore the amplitudes can be evolved with respect to $\mu$.  
Because of that, by suggestion of M.~Krawczyk,  the approach got the name of Infra-Red Evolution Equations (IREE).

IREE method proved to be quite productive in spin physics for calculating 
the spin structure function $g_1$ 
in Ref.~\cite{bemr}, 
where $g_1$ was calculated in DLA, and in Ref.~\cite{egt}, where running coupling effects for $g_1$ were accounted for. 
Besides, calculating the parton helicities in DLA was used in Ref.~\cite{ehel} for solving the Proton Spin Problem. 
We discuss these items in Sects.~II,III and Sect.~IV is for concluding remarks. 

\section{Calculating the spin structure function $g_1$ in DLA} 

The spin structure function $g_1$ is related to the longitudinal spin-flip processes. It includes both perturbative 
and non-perturbative contributions. The standard theoretical instrument to describe $g_1$ is 
QCD Factorization. According to this concept, $g_1$ is represented through convolutions of perturbative component 
$g_1^{pert}$ and initial parton distributions $\Phi$ which are essentially non-perturbative and are mimicked by fits: 

\begin{equation}\label{fact}
g_1 (x, Q^2) = g_{1~q}^{pert} \otimes \Phi_q + g_{1~g}^{pert} \otimes \Phi_g,
\end{equation}
where the subscripts $q$ and $g$ refer to quarks and gluons respectively. The arguments of 
$g_1$ in Eq.~(\ref{fact}) are virtuality $q^2= - Q^2$ of the virtual photon momentum $q$ and $x= Q^2/(2Pq)$, with $P$ being the initial 
hadron momentum;   $\Phi_{q,g}$ stand for 
initial quark and gluon distributions, they play the role of probabilities to find a polarized parton in the hadron; $g_{1~q}^{pert}$ and $g_{1~g}^{pert}$ denote the perturbative components. They correspond to DIS off the initial partons.    
Besides explicit dependence on $x$ and $Q^2$, they depend 
implicitly on the factorization scale $\mu^2$. The sign $\otimes$ in Eq.~(\ref{fact}) denotes integration over the initial parton momenta, 
which in turn depends on the specific form of Factorization.  
The most-frequently used form is Collinear Factorization, where the initial parton (both quark and gluon) momentum $p$ has the longitudinal component only: 

\begin{equation}\label{ppcol}
p = \beta P,
\end{equation}
with $0 < \beta < 1$, and therefore Eq.~(\ref{fact}) in Collinear Factorization is 

\begin{equation}\label{factcol}
g_1 (x, Q^2) = \int_x^1 \frac{d \beta}{\beta} \left[g_{1~q}^{pert} (x/\beta, Q^2)\; \Phi_q (\beta) + 
g_{1~g}^{pert} (x/\beta, Q^2)\; \Phi_g (\beta) \right].
\end{equation}

In the Born approximation $ g_{1~q}^{pert} (x, Q^2)= \delta (1- x)$ and $ g_{1~g}^{pert} (x, Q^2)= 0$. 
The most widespread theoretical method for calculating $g_1$ is DGLAP\cite{dglap}. DGLAP was suggested 
for operating in the kinematic region 

\begin{equation}\label{dglapkin}
 x \sim 1, ~~Q^2 \gg \mu^2,
\end{equation}
where $\mu$ stands for a mass scale. 
In what follows we will address the region (\ref{dglapkin}) as DGLAP region. 
DGLAP formulae  work pretty well in this region  
but fail to meet experimental data at $x \ll 1$. Indeed, the DGLAP small-$x$ asymptotics of $g_1$ looks like 

\begin{equation}\label{dglapas}
g_1^{pert~DGLAP} \sim e^{\sqrt{c\ln(1/x) \ln(Q^2)}}
\end{equation}
and it rises at $x \to 0$ too slowly compared to experimental data. The way out was proposed in Ref.~\cite{abfr}, where it was 
suggested to complement $g_1^{pert~DGLAP}$ with the suitable fits $\Phi^{DGLAP}_{q,g}$ which rise fast at small $x$. Several 
types of such fits were suggested in Ref.~\cite{abfr}. Eventually, thanks to efforts of many authors, the standard form of DGLAP fits was fixed as follows: 

\begin{equation}\label{fit}
\Phi (x) = N x^{- a} (1 -x)^b (1 + c x^d),
\end{equation}
 with $N,a,b,c,d$ being free parameters, all of them positive. The factor $x^{-a}$ rises much steeper than the perturbative contribution 
  (\ref{dglapas}) at $x \to 0$, so it is this factor that fixes the  small-$x$ asymptotics of $g_1$:

  \begin{equation}\label{dglapfitas}
  g_1 \sim x^{-a}.
  \end{equation}
   Note that DGLAP coefficient functions and 
  anomalous dimensions do not account for total resummation of DL terms $\sim \alpha_s \ln^2 (1/x)$. 
  Such terms are small  and can be neglected in the DGLAP region at $x \sim 1$.  
  However, they become leading contributions at  $x \ll 1$. Total resummation of DL contributions to $g_1$ was made in Refs.~\cite{bemr} and 
  explicit expressions for the non-singlet, $g_1^{pert~NS}$ and singlet, $g_1^{pert~NS}$ components of $g_1^{pert}$ were obtained. 
  Pushing $x \to 0$ and applying the Saddle-Point method to these expressions led to the asymptotics of the Regge type:

  \begin{equation}\label{assns}
 g_1^{pert~NS} \sim x^{-\Delta_{NS}}(Q^2/\mu^2)^{-\Delta_{NS}/2},~~g_1^{pert~S} \sim x^{-\Delta_{S}}(Q^2/\mu^2)^{-\Delta_{S}/2},
  \end{equation}
 with $\Delta_{NS}$ and $\Delta_{S}$ being intercepts. Under the approximation of fixed $\alpha_s$, the intercepts are:

 \begin{equation}\label{deltasns}
 \Delta_{NS} = (2 \alpha_s C_F/\pi)^{1/2} \sqrt{\frac{1 + \sqrt{1 + 4/(N C_F)}}{2}},~~ \Delta_S = 3.45\; \sqrt{\frac{\alpha_s N}{2 \pi}}, 
 \end{equation}
 where $C_F = (N^2 - 1)/(2 N) = 4/3$. It is worth mentioning  that quark contributions to $g_1$ tend to diminish $\Delta_S$. When they are dropped, the 
 purely gluon intercept $\Delta^g_S$ is higher than $\Delta_S$:

\begin{equation}\label{deltag}
\Delta^g_S = 3.66\;\sqrt{\frac{\alpha_s N}{2 \pi}}.
\end{equation}

Eq.~(\ref{deltag}) was confirmed in Ref.~\cite{kovchagreem} with using an alternative method. The main drawback of Eqs.~(\ref{deltasns},\ref{deltag}) is 
treating $\alpha_s$ as a fixed parameter. With running $\alpha_s$ effects accounted for, the both intercept become just numbers: 

\begin{equation}\label{deltarun}
\Delta_{NS} = 0.42,~~\Delta_S = 0.86. 
\end{equation}

Therefore, accounting for DL contributions guarantees the Regge asymptotics of $g_1$. It makes redundant keeping the singular factor $x^{-a}$ in 
Eq.~(\ref{fit}) and leads to simplifying 
$\Phi_{q,g}$ down to normalizations $N_{q,g}$: 

\begin{equation}\label{phin}
\Phi_q \approx N_q,~~\Phi_g \approx N_g.
\end{equation}

 We stress that only total resummation of DLs leads to the Regge asymptotics. Neither NLO nor 
N$^n$LO ~DGLAP asymptotics (n = 2,3,..) are of the Regge type, see Ref.~\cite{helq} for detail. 

\section{Proton Spin Problem}

Proton Spin Problem appeared in 1987, when EMC Collaboration reported\cite{emc} that quarks carry a small fraction $S_q^{EMC}$ of the proton 
spin $S_P= 1/2$ only: 

\begin{equation}\label{emc}
S_q^{EMC} = 0.126 \pm 0.010_{syst} \pm 0.015_{stat}
\end{equation}
 
 A natural way out of this situation was to suggest that the unregistered part $S_g$ of $S_P$ is carried by gluons and therefore

 \begin{equation}\label{spinqg}
 S_q + S_g = \frac{1}{2}.
 \end{equation}

Alternative points of view stems from the non-relativistic vision of proton as a compound system of three quarks. There was suggested 
to account for existence of
the axial anomalies\cite{anom} as well as Orbital  Anomalous Momenta (OAM)\cite{oam} 
of quarks, $L_q$ and gluons, $L_g$. The latter 
case modifies Eq.~(\ref{spinqg}) as follows:
 
 \begin{equation}\label{spinqgl}
 S_q + S_g + L_q + L_g= \frac{1}{2}.
 \end{equation} 

New data on $S_{q,g}$ came from RHIC\cite{rhic}. Throughout the paper we denote the RHIC data as $\bar{S}_{q,g}$: 

\begin{eqnarray}\label{sexp}
0.15 \leq \bar{S}_q \leq 0.20,
~~~0.13 \leq \bar{S}_g \leq 0.24.
\end{eqnarray} 

$S_{q,g}$ are related to parton helicities $h_{q,g}$: 
 
 \begin{eqnarray}\label{shqg}
S_q &=& \frac{1}{2} \int_0^1 dx ~h_q\left(x \right),
\\ \nonumber
 S_g &=&  \int_0^1 dx ~h_g\left(x \right),
\end{eqnarray}
where $x$ is the momentum fraction carried by the parton. The $Q^2$-dependence of $h_{q.g}$ is not written explicitly because $Q^2$ at RHIC is fixed: 
$Q^2 = 10$~GeV$^2$.   The RHIC data $ \bar{S}_{q,g}$ 
are related to the helicities as follows: 

\begin{eqnarray}\label{sbarqg}
\bar{S}_q &=& \frac{1}{2} \int_{x_1}^1 dx ~h_q\left(x \right),
\\ \nonumber
\bar{S}_g &=&  \int_{x_2}^1 dx ~h_g\left(x \right),
\end{eqnarray} 
where 

\begin{equation}\label{x12}
x_1 = 0.001,~~x_2 = 0.05
\end{equation}

In what follows we will 
denote $\Delta \bar{S}_{q,g}$  the intervals of $\bar{S}_{q,g}$ corresponding 
to the RHIC data in (\ref{sexp}) and denote 
$S^{\prime}_{q,g}$ the spin contributions $S_{q,g}$ coming from the regions of $x$ beyond the  intervals in Eq.~(\ref{x12}) :

\begin{eqnarray}\label{sprimeqg}
S^{\prime}_q &=& \frac{1}{2} \int_0^{x_1} dx ~h_q\left(x \right),
\\ \nonumber
 S^{\prime}_g &=&  \int_0^{x_2} dx ~h_g\left(x \right).
\end{eqnarray}

Combining Eqs.~(\ref{shqg},\ref{sbarqg},\ref{sprimeqg}), we write down $S_{q,g}$ as follows: 

\begin{eqnarray}\label{sqg}
S_q &=&   \bar{S}_q + S^{\prime}_q,
\\ \nonumber
S_g &=&   \bar{S}_g + S^{\prime}_g,
\end{eqnarray} 
 where $\bar{S}_{q,g}$ come from RHIC while $S^{\prime}_{q,g}$ have to be calculated. There are known different ways of calculating $S^{\prime}_{q,g}$ 
 in the literature. Calculations in Ref.~\cite{w} are based on the DGLAP technique whereas Ref.~\cite{kovch} exploit the KPSCTT method.  
  The common feature of these approaches is 
  involving parton OAMs as a mandatory requirement, otherwise they are widely different.
   Indeed, DGLAP is supposed to operate at $x \sim 1$, 
  so it cannot be used reliably at $x \sim x_1$; note that it accounts for DLs coming from few first loops only.
  In contrast, KPSCTT is based on all-order summations of DLs and it yields the small-$x$ asymptotics only which can be used reliably at $x < 10^{-6}$ as shown in Ref.~\cite{egtg1sum}. Therefore, a significant part of the integration region in Eq.~(\ref{sprimeqg}) is beyond the reach of 
  both DGLAP and KPSCTT as shown in Fig.~1.  
  
\begin{figure}\label{ermolaev2026fig3}
\includegraphics[width=.6\textwidth]{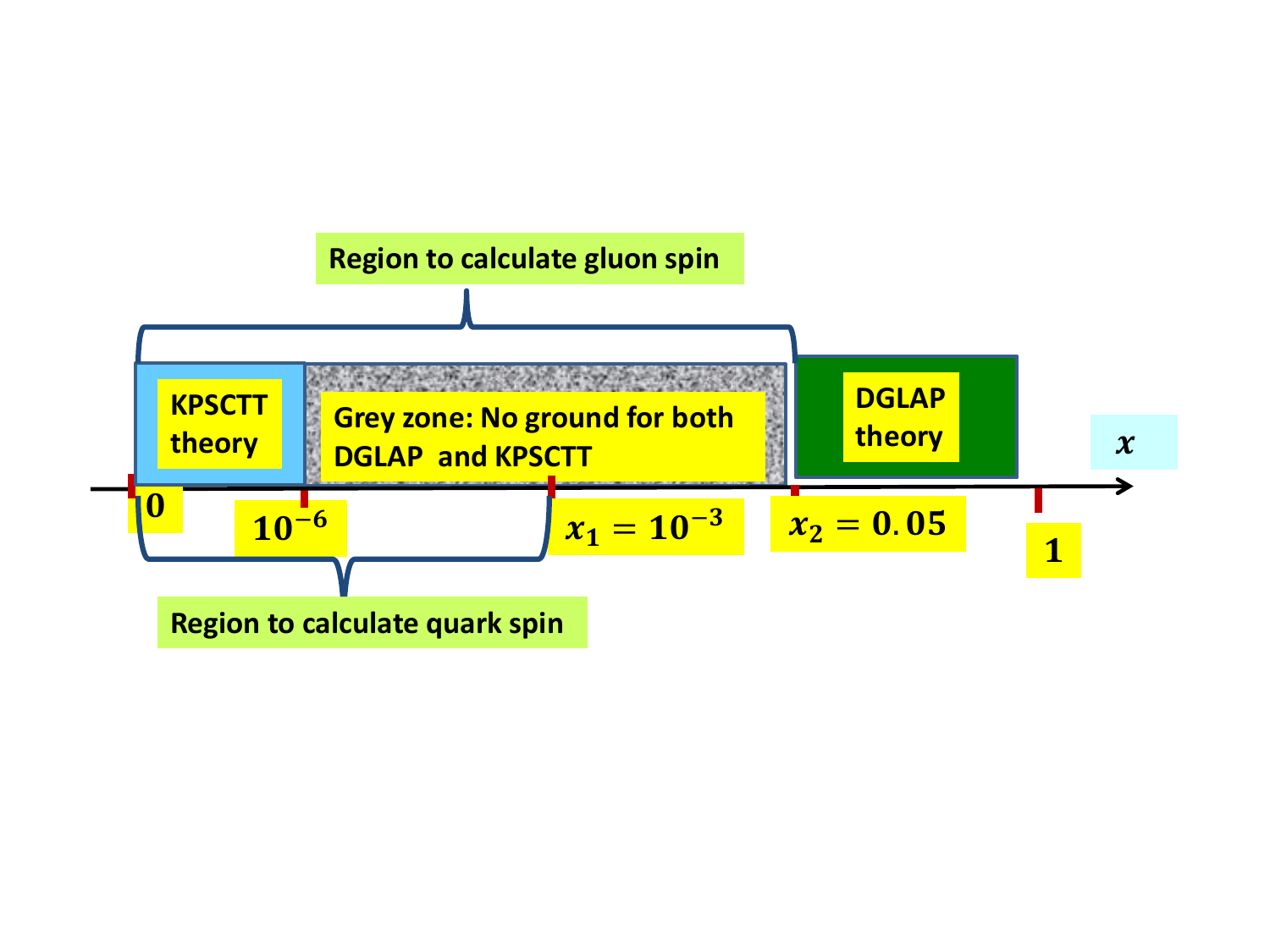}
\caption{\label{ermolaev2026fig3} Blue block on the left and green block on the right denote theoretically grounded regions of KPSCTT and DGLAP while 
none of these approaches should be used within the grey zone in the middle.}
\end{figure}
  
  Nonetheless  despite such huge difference between the approaches and obvious theoretical drawbacks, both Ref.~\cite{w} and Ref.~\cite{kovch}  
equally well agree with Eq.~(\ref{spinqgl}) and at the same time they do not agree with Eq.~(\ref{spinqg}). The natural explanation of this fact is that the main instrument for calculating $S^{\prime}_{q,g}$ is  not theoretical apparatuses of those approaches but phenomenological fits 
(like the one of Eq.~(\ref{fit})) they involve. 

In contrast to Refs.~\cite{w,kovch}, we calculate $S^{\prime}_{q,g}$ with the method theoretically grounded at  
$1 >x > 0$ .  
The quark and gluon helicities $h_{q,g}$ contain both perturbative and non-perturbative contributions, so we use Collinear 
form of QCD Factorization, arriving at the following equations: 

\begin{eqnarray}\label{hqgfact}
h_q &=& f_{qq} N_q + f_{qg} N_g,
\\ \nonumber
h_g &=& f_{gq} N_q + f_{gg} N_g,
\end{eqnarray}
where we have used the approximation (\ref{phin}) for $\Phi_{q,g}$ and denoted $f_{ij}, (i,j = q,g)$ the involved 
parton-parton amplitudes 
calculated in Refs.~\cite{ehel,ehelq}. They include both DLA and DGLAP contributions, so they work at any $x$. Combining Eq.~(\ref{hqgfact}) with Eq.~(\ref{sbarqg}), 
we represent $\bar{S}_{q,g}$ through $f_{ij}$:

\begin{eqnarray}\label{eqsbar}
\bar{S}_q &=&  \frac{N_q}{2} \int^1_{x_1} dx f_{qq} (x) +  \frac{N_g}{2} \int^{1}_{x_1} dx f_{qg} (x),
\\ \nonumber
\bar{S}_g &=& N_q \int^1_{x_2} dx f_{gq} (x) + N_g \int^{1}_{x_2} dx f_{gg} (x).
\end{eqnarray} 

Combining Eq.~(\ref{sprimeqg}) and (\ref{hqgfact}), we represent $S^{\prime}_{q,g}$ in the similar way:

\begin{eqnarray}\label{eqsprime}
S^{\prime}_q   &=&   \frac{N_q}{2} \int_{0}^{x_1} dx f_{qq} (x) +  \frac{N_g}{2} \int_{0}^{x_1} dx f_{qg} (x),
\\ \nonumber
S^{\prime}_g   &=&  N_q \int_{0}^{x_2} dx  f_{gg} (x) + N_g \int_{0}^{x_2} dx f_{gg} (x).
\end{eqnarray}
 
In contrast to $f_{ij}$, non-perturbative contributions in Eqs.~(\ref{eqsbar},\ref{eqsprime}) are unknown and have to be specified. We use to this end 
Eq.~(\ref{eqsbar}), where the l.h.s. is known from the RHIC data. Once they have been known, we substitute then in Eqs.~(\ref{eqsprime}), making its r.h.s. 
known and find $S^{\prime}_{q,g}$. Eventually we obtain that accounting for $S^{\prime}_{q,g}$ changes the intervals $\Delta S_q$ and $\Delta S_g$ of 
Eq.~(\ref{sexp}) to

\begin{eqnarray}\label{deltas}
\Delta S_q &=& \Delta \bar{S}_q + \Delta S^{\prime}_q = \Delta \bar{S}_q ( 1 + 0.18),
\\ \nonumber
\Delta S_g &=& \Delta \bar{S}_g + \Delta S^{\prime}_g =   \Delta \bar{S}_g ( 1 + 0.85).
\end{eqnarray} 
 
This result is illustrated in Fig.~2, where the slanted line accommodates $s_{q,g}$ obeying Eq.~(\ref{spinqg}). 
\begin{figure}\label{ermolaev2026fig4}
\includegraphics[width=.4\textwidth]{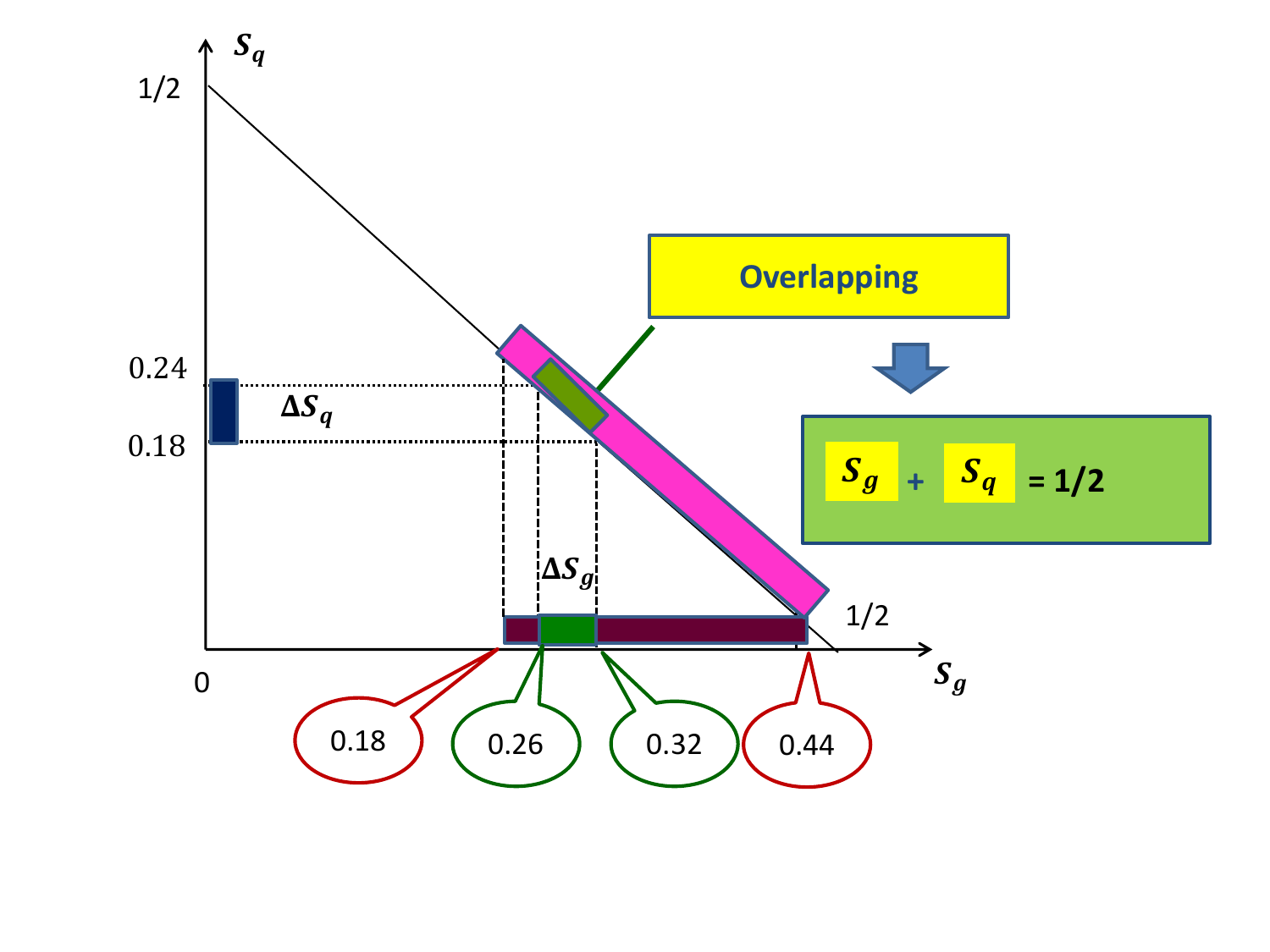}
\caption{\label{ermolaev2026fig4} Projections of $\Delta S_q$ and $\Delta S_g$ of Eq.~(\ref{deltas}) on the slanted line, where $S_q + S_g = 1/2$, overlap, i.e. the
values of $S_{q,g}$ of Eq.~(\ref{deltas}) within this interval (green block) obey the requirement $S_q + S_g = 1/2$.}
\end{figure}

We stress that Eq.~(\ref{deltas}) does not involve the parton OAMs. This does not mean that we argue against involving OAM but shows that 
introducing OAM is not mandatory. Moreover, OAM involves transverse components of the initial parton momenta which are skipped in 
the framework of Collinear Factorization. In other words, OAM is incompatible with Collinear Factorization. 

\section{Conclusion}   

In this talk, we have reported a brief historical introduction to Double-Logarithmic Approximation, focusing on its milestones. 
We also considered applications of DLA to high-energy spin physics. First, we discussed the spin structure function $g_1$ 
in DLA and then showed that using DLA for description of the parton helicities easily solves Proton Spin Puzzle 
even without accounting for parton OAMs. 
Finally, we demonstrated that including OAMs contributions in consideration is incompatible with Collinear Factorisation and therefore 
the papers that combined these two items should be revised.  \\

\textbf{DECLARATION of COMPETING INTEREST}

The author declares that he have no known competing financial interests or personal relationships that could have appeared to 
influence the work reported in this paper\\

 \textbf{DATA AVAILABILITY}

No data was used for the research described in the article\\

\acknowledgements

I am grateful to Organizing Committee of DSPIN-2026 for financial support.

\end{document}